\documentclass[sigconf,nonacm,screen]{acmart}

\usepackage{graphicx}
\usepackage{amsmath}
\usepackage{microtype}
\usepackage{xurl}
\usepackage{balance}
\usepackage{enumitem}

\AtBeginDocument{}

\graphicspath{{../}}

\setlist[itemize]{label={}, leftmargin=0pt, itemindent=0pt, labelwidth=0pt, labelsep=0pt, itemsep=1pt, topsep=2pt}

\AtBeginDocument{%
  \setlength{\abovedisplayskip}{6pt plus 2pt minus 2pt}%
  \setlength{\belowdisplayskip}{6pt plus 2pt minus 2pt}%
  \setlength{\bibsep}{1pt}%
}

\makeatletter
\newcommand{\pubheadfoot}{\@headfootfont\color{black!70}}
\def\@authorfont{\fontsize{10.5}{13}\selectfont\normalfont}
\def\@affiliationfont{\fontsize{8.5}{11}\selectfont\normalfont\color{black!75}}
\g@addto@macro\@mkauthors{%
  \global\setbox\mktitle@bx=\vbox{\unvbox\mktitle@bx\vspace{11pt}}%
}
\AtBeginDocument{%
  \raggedbottom
  \fancypagestyle{firstpagestyle}{%
    \fancyhf{}%
    \renewcommand{\headrulewidth}{0pt}%
    \fancyfoot[C]{\pubheadfoot\thepage}%
  }%
  \fancypagestyle{standardpagestyle}{%
    \fancyhf{}%
    \renewcommand{\headrulewidth}{0.4pt}%
    \renewcommand{\headrule}{{\color{black!25}\hrule\@height\headrulewidth\@width\headwidth\vskip-\headrulewidth}}%
    \fancyhead[L]{\pubheadfoot\pubshorttitle}%
    \fancyhead[R]{\pubheadfoot\shortauthors}%
    \fancyfoot[C]{\pubheadfoot\thepage}%
  }%
  \pagestyle{standardpagestyle}%
}
\makeatother

\newcommand{\pubshorttitle}{Scaling Engineering Judgment at Roblox}

\title{Scaling Engineering Judgment at Roblox:\texorpdfstring{\\}{} Building Safe Autonomy into AI Code Review}

\author{Kushan Mehta}
\affiliation{\institution{Roblox}\country{kmehta@roblox.com}}

\author{Andrew Swerdlow}
\affiliation{\institution{Roblox}\country{acs@roblox.com}}

\author{Sepideh Setayeshfar}
\affiliation{\institution{Roblox}\country{ssetayeshfar@roblox.com}}

\author{David Rahn}
\affiliation{\institution{Roblox}\country{drahn@roblox.com}}

\renewcommand{\shortauthors}{Mehta et al.}

\begin{document}

\begin{abstract}
AI coding agents are making software dramatically cheaper and faster to write, shifting the engineering bottleneck from generating changes to knowing which ones to trust. That challenge is especially acute at Roblox's scale, where every change ships toward a live platform serving 138 million daily active users,\footnotemark{} millions of creators, and infrastructure moving over 18 trillion messages a day~\cite{lu2026kafka}.

To meet that challenge, we built our AI code review agent as a platform that lets every team encode its own standards and risk boundaries, scaling their engineering judgment to every pull request. It has since reviewed more than 400,000 pull requests spanning more than 350 million lines of code, and it now performs over 30,000 reviews every week across thousands of repositories. Engineers act on 73\% of its findings, 91\% of its clean sign-offs hold up, and it has autonomously landed more than 15,000 pull requests under engineer-defined guardrails.\footnotemark{} In this paper, we share what we learned along the way: how we measure review judgment rigorously, adapt an AI reviewer across diverse codebases, separate code correctness from blast radius to govern autonomous merges safely, and engineer the serving stack to cut average review cost by more than 86\% while improving median latency 3$\times$.
\end{abstract}

\maketitle
\footnotetext[1]{Based on Q3 2026 data.}
\footnotetext[2]{As of December 7, 2026.}

\hypersetup{
  pdftitle={Scaling Engineering Judgment at Roblox: Building Safe Autonomy into AI Code Review},
  pdfauthor={Kushan Mehta, Andrew Swerdlow, Sepideh Setayeshfar, David Rahn},
  pdfkeywords={AI code review, software engineering, LLM agents, multi-model ensemble, Alignment Engine, autonomous merge, prompt caching, evaluation},
}
\ifxetex
  
\fi

\section{Introduction}

As AI accelerates how we build software at Roblox~\cite{grinstead2026builders}, code review has become an even more critical checkpoint for keeping our systems safe and reliable. Yet human review is inherently serial, and effective review takes far more than reading a diff in isolation: it requires understanding how a change fits the surrounding architecture, which assumptions it might affect, and what teams have learned from operating similar systems in~production.

Rather than treating automation as a substitute for human oversight, we use it to shift where engineering attention operates: from inspecting every routine diff line by line to codifying domain standards, evaluation suites, and explicit risk boundaries directly into the delivery pipeline, so every change clears a high bar and engineers can focus their deepest attention on the architectural and high-risk changes where human judgment matters most.

Earlier this year, we shared how we taught AI to think like Roblox engineers~\cite{swerdlow2026alignment} through our Alignment Engine and exemplars, encoding institutional knowledge into automated guardrails that our code review agent applies during review. Since then, we have expanded the agent to reason across the broader codebase, learn continuously from review feedback and production outcomes, and autonomously approve and merge eligible changes under layered, owner-defined safeguards. Today, the agent reviews a significant share of Roblox's code changes.

\begin{figure*}[t]
  \centering
  \includegraphics[width=0.94\textwidth, trim=32bp 58bp 30bp 44bp, clip]{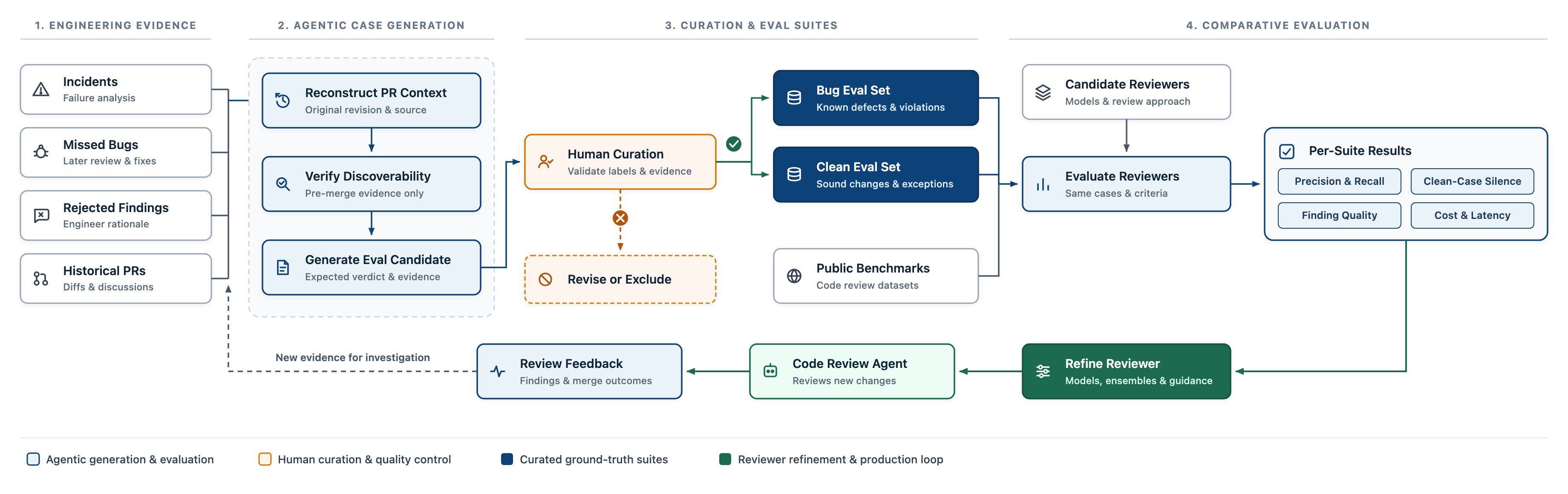}
  \caption{Engineering evidence becomes verified candidates, curated evaluation suites, and comparative benchmarks that continuously refine the code review agent.}
  \Description{Across four stages, engineering evidence from incidents, missed bugs, rejected findings, and historical PRs flows through agentic case generation, human curation into bug and clean eval suites alongside public benchmarks, and comparative evaluation to refine the code review agent.}
  \label{fig:incident-learning-loop}
\end{figure*}

\section{Measuring Review Quality at Scale}\label{sec:measuring}

We hold every pull request to the same quality bar, whether authored by a human engineer or an AI coding agent. Holding that bar at Roblox means operating across thousands of repositories that span a wide range of programming languages, frameworks, architectural patterns, and operational requirements. Because what counts as a genuine defect versus an intentional design tradeoff varies sharply across these environments, one-size-fits-all review falls short; building the agent to adapt to the conventions and context of each codebase is essential. Qualitative feedback from engineers helps us see where the agent adds value and where it misses local nuance, but at over 30,000 reviews a week, anecdotes alone cannot tell us whether it is performing consistently across every team and repository. We built deep production observability into the agent from the start to measure real-world performance across every review, paired with rigorous offline evaluations that guide how we evolve the system.

Two questions anchor how we measure the quality and performance of the agent in production, capturing the tension between precision and recall. A conservative agent avoids noise but lets real defects slip through; an aggressive one catches more bugs but buries authors in low-value comments. Across the pull requests the agent reviews, we evaluate both together:

\begin{itemize}
  \item \textbf{Precision:} When the agent raises a finding, is it worth acting on? Acceptance rate, or how often engineers act on a finding with a code change, has increased from 24\% at launch to 73\% today.
  \item \textbf{Recall:} Does the agent catch the issues that matter? LGTM (looks good to me) alignment, or how often a clean sign-off holds up without a human reviewer, another AI agent, or other automations later catching an issue that requires a code change, stands at 91\%~today.
\end{itemize}

Instead of relying on surface-level signals like whether a comment thread was resolved or upvoted, we analyze the full lifecycle of each review: comparing the commit the agent reviewed against the commit that merged, reading the discussion and reply sentiment, and checking whether the underlying concern was actually addressed. Every miss after a clean review is a learning signal: we analyze what the agent overlooked, separating genuine defects from unwritten team conventions so repository owners can turn tribal knowledge into new exemplars.

\section{Offline Evaluations and\texorpdfstring{\\}{ }Continuous Learning}\label{sec:offline-evals}

Offline evaluations let us measure the implications of every major architectural change, prompt refinement, or model upgrade before rollout. Public benchmarks for agentic coding provide a useful signal, but the decisive test for us is how well the agent reviews real Roblox code against our own architecture, frameworks, and engineering standards. Our internal suites run the agent against more than 600 curated historical Roblox pull requests: nearly 500 contain verified defects the agent must catch, and more than 100 are clean changes and nuanced edge cases where LLMs are prone to false alarms, but where domain experts confirmed the code is sound and the agent must stay silent.

To keep those benchmarks representative and test against our hardest real-world failure modes, we continuously expand the bug and clean suites from production incidents, bugs caught later in review, rejected findings, and historical pull requests (Figure~\ref{fig:incident-learning-loop}):

\begin{itemize}
  \item \textbf{Reconstruct:} Agents trace an incident to the introducing pull request, or pull the review thread for a missed bug or rejected finding, and reconstruct the exact revision and surrounding source tree from review time.
  \item \textbf{Verify discoverability:} The pipeline confirms the defect or exception was identifiable from pre-merge code and context alone, without outage hindsight.
  \item \textbf{Curate ground truth:} Engineers validate every candidate's label and supporting evidence before it enters the suite, combining agentic scale with human-curated ground truth.
\end{itemize}

Beyond validating model upgrades, these evaluations actively drive how we improve the agent. We use agent swarms to analyze evaluation misses across our hardest bugs and surface candidate improvements, with engineers in the loop making the judgment call on which changes generalize across the codebase versus which would overfit the benchmark. Alongside verdict accuracy, our grading framework scores the reasoning and communication in each review: whether findings ground claims in concrete code paths, trace consequences beyond the diff, assign proportionate severity, and offer clear guidance. We also complement our internal suites with popular open-source code review benchmarks to calibrate performance against published results from leading commercial tools. While third-party tools are understandably designed to generalize across broad customer bases, catching our subtlest defects often depends on proprietary architectures, internal context, and domain conventions that external vendors lack both the visibility and the product incentive to optimize around, making a system purpose-built for Roblox's codebase meaningfully more effective in practice.

Continuous learning also happens directly in production. As engineers accept findings, push back on comments, or explain why a pattern is an intentional tradeoff, the agent automatically learns from those outcomes and their underlying rationale, weighing past helpful and unhelpful examples to suppress recurring false alarms while sharpening high-value detections. Within an active pull request, follow-up passes build on the prior discussion and commits to focus strictly on unresolved concerns and new changes. Building on our incident-reconstruction architecture, we are also prototyping a self-curating memory layer that automatically turns hard-won lessons from production incidents into guidance for future reviews, complementing the expert judgment encoded through exemplars and our existing feedback learning loops.

\begin{figure*}[t]
  \centering
  \includegraphics[width=0.96\textwidth, trim=34bp 35bp 34bp 34bp, clip]{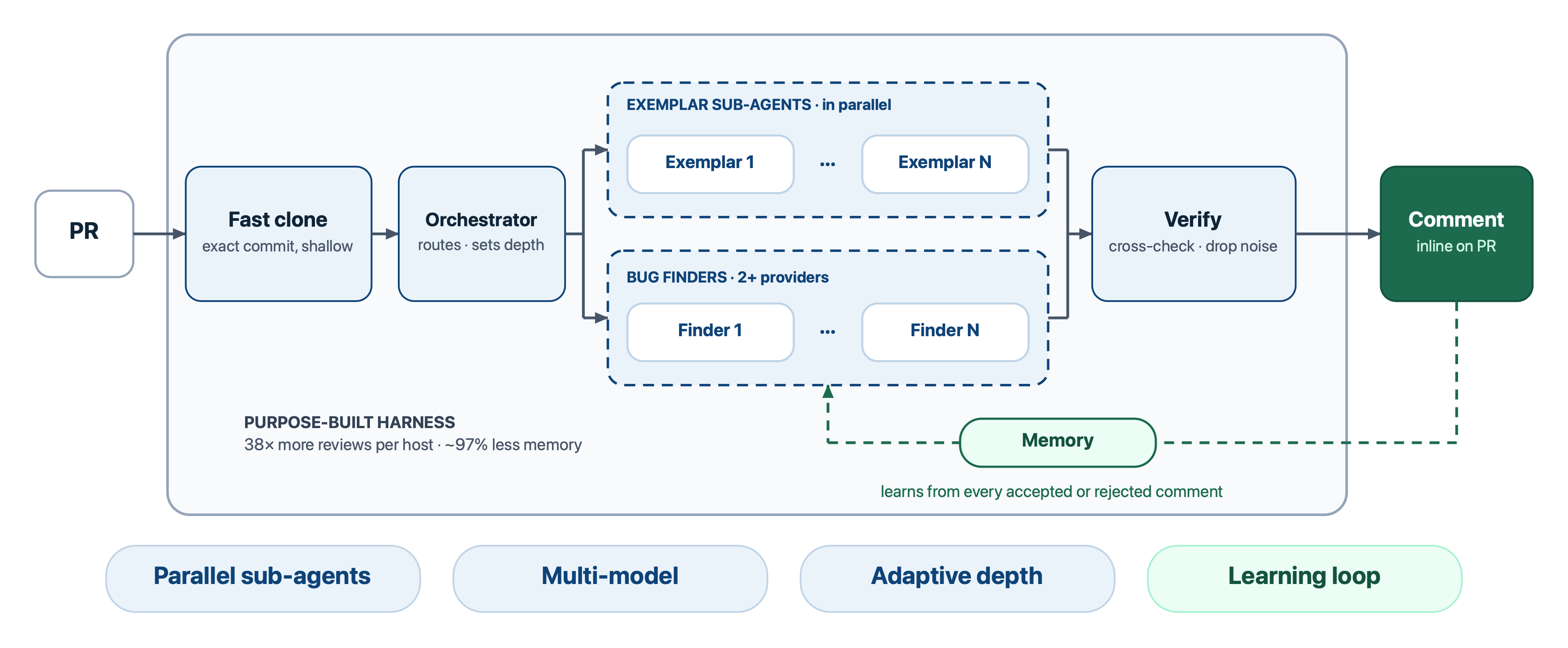}
  \caption{On our purpose-built harness, each review fans out across isolated exemplar sub-agents and our multi-provider model parliament, verifying findings before commenting inline and learning from engineer feedback.}
  \Description{A pull request enters a purpose-built harness through a fast shallow clone of the exact commit and an orchestrator that routes and sets review depth, fanning out in parallel to exemplar sub-agents and multi-provider bug finders before cross-checking and verifying findings, commenting inline on the pull request, and learning from every accepted or rejected comment.}
  \label{fig:review-architecture}
\end{figure*}

\section{Inside the Review Architecture}\label{sec:architecture}

High-signal code review across a diverse codebase requires adapting to local domain standards, understanding the history and intent behind a change, catching subtle bugs across modules, and scaling investigation depth to technical complexity. Our review architecture brings those capabilities together through isolated exemplar sub-agents, codebase and intent context, a multi-provider model parliament, and adaptive review depth (Figure~\ref{fig:review-architecture}).

\subsection{Scaling Institutional Knowledge\texorpdfstring{\\}{ }Without Context Bloat}

Through the Alignment Engine, engineers capture hard-won domain intuition in natural-language exemplars that pair the code pattern to detect with the architectural reasoning and production failure modes behind it, along with concrete examples and legitimate exceptions. Organized in a layered hierarchy across global, group, and repository scopes with path and glob targeting, exemplars turn one-off review insights into permanent guardrails that every pull request deterministically inherits based on its organization, codebase, and modified files. Before rolling an exemplar out, engineers test it in an interactive playground against historical pull requests where it should flag a violation and clean changes where it must stay silent, verifying precision and recall up front.

Packing all of that guidance into an \texttt{AGENTS.md} file or a single prompt works for a few instructions, but breaks down at scale as dozens of competing rules bloat context and dilute model attention. Because LLMs perform best on narrow tasks with tailored context, the Alignment Engine fans out every matching exemplar as an isolated, parallel sub-agent alongside the open-ended review for general bugs. Deterministic glob targeting guarantees an exemplar runs whenever its files are touched, and isolated execution ensures that adding new exemplars never degrades accuracy on existing~ones.

\subsection{Context Beyond the Diff}

An isolated diff rarely tells the whole story: judging a change well means understanding how callers and contracts fit together, why the existing code evolved into its current shape, and what the author intended to accomplish. Beyond exploring the surrounding codebase and polyrepo context, the agent draws on repository history, related changes, and linked engineering context within the review's authorized permissions, grounding its judgment in both system history and author intent.

\subsection{A Multi-Model Parliament}

Just as human code review relies on a second pair of eyes rather than the author grading their own work, an AI reviewer needs to be independent of the agent that wrote the code. A model reviewing its own output inherits the same assumptions and blind spots that produced the change in the first place, and any single model pass on a complex diff can still miss a subtle edge case or follow one execution path while overlooking another.

To avoid that bias, our review agent operates as an independent entity detached from the coding agent and session that authored the change, running an ensemble of at least two models from different providers on every review. One model can surface what another missed or challenge an assumption it accepted, and rather than pooling raw outputs that would multiply noise, candidate findings are cross-examined, adjudicated, and verified against the surrounding codebase before reaching the author. In practice, this cross-provider parliament consistently outperforms single-vendor review tools and regularly catches deep logic bugs and critical issues even after thorough review passes during the coding phase. Every ensemble configuration is evaluated for measurable gains in precision and recall against its latency and inference cost.

\subsection{Adaptive Review Depth}

An experienced engineer does not spend the same effort reviewing a documentation update as a concurrency change in a core service. Two pull requests with the same line count can differ vastly in technical complexity, so adaptive review depth scales investigation effort to how complex a change is to reason about. Because every review already runs our multi-provider model parliament, isolated exemplar sub-agents, and codebase exploration tools, even our fastest baseline pass is thorough. For straightforward changes like unit tests or documentation updates, that baseline delivers a fast, high-signal review; for changes involving intricate control flow, concurrency, or cross-module state, the agent adapts its model mix and scales up reasoning effort, parliament breadth, and multi-step exploration across the repository.

\section{Reshaping the Review Loop in Production}\label{sec:engineering-attention}

Traditionally, thorough code review required a teammate to context-switch out of deep work, read a diff line by line, and go back and forth with the author over multiple rounds to catch defects and enforce team conventions. As coding agents increased the volume of pull requests, that serial human loop became a growing tax on engineering time.

Pairing isolated exemplars, a multi-model parliament, and continuous evaluation has reshaped that workflow. Once a pull request opens, the agent reviews the change within minutes, and authors, working alongside their coding agents, can iterate with it across multiple rounds to resolve logic bugs, invariant violations, and cross-system regressions before a teammate ever opens the diff. Over the last three months, compared with the same period last year, review comments per pull request rose by 59\%, with the code review agent contributing nearly two-thirds of all actionable review feedback. Acceptance rate held steady and continued to improve over the same window, indicating deeper, more thorough reviews rather than more noise.

We have also made the same review agent that runs in production available through a CLI and an agent skill, so engineers and their coding agents can review uncommitted changes locally and shift review even further left before opening a pull request. By handling those iterative review cycles, our agent changes where engineers spend their energy. Instead of burning cycles on routine review round-trips, engineers can focus their attention where it compounds: encoding team standards and risk boundaries into the review system, shaping system architecture, and driving higher-level product and business outcomes. Across Roblox, platform reliability and availability have stayed at or above target even as code volume grows, and we monitor those outcomes alongside review metrics as coverage and autonomy expand.

\begin{figure}[t]
  \centering
  \includegraphics[width=\columnwidth, trim=80bp 66bp 80bp 66bp, clip]{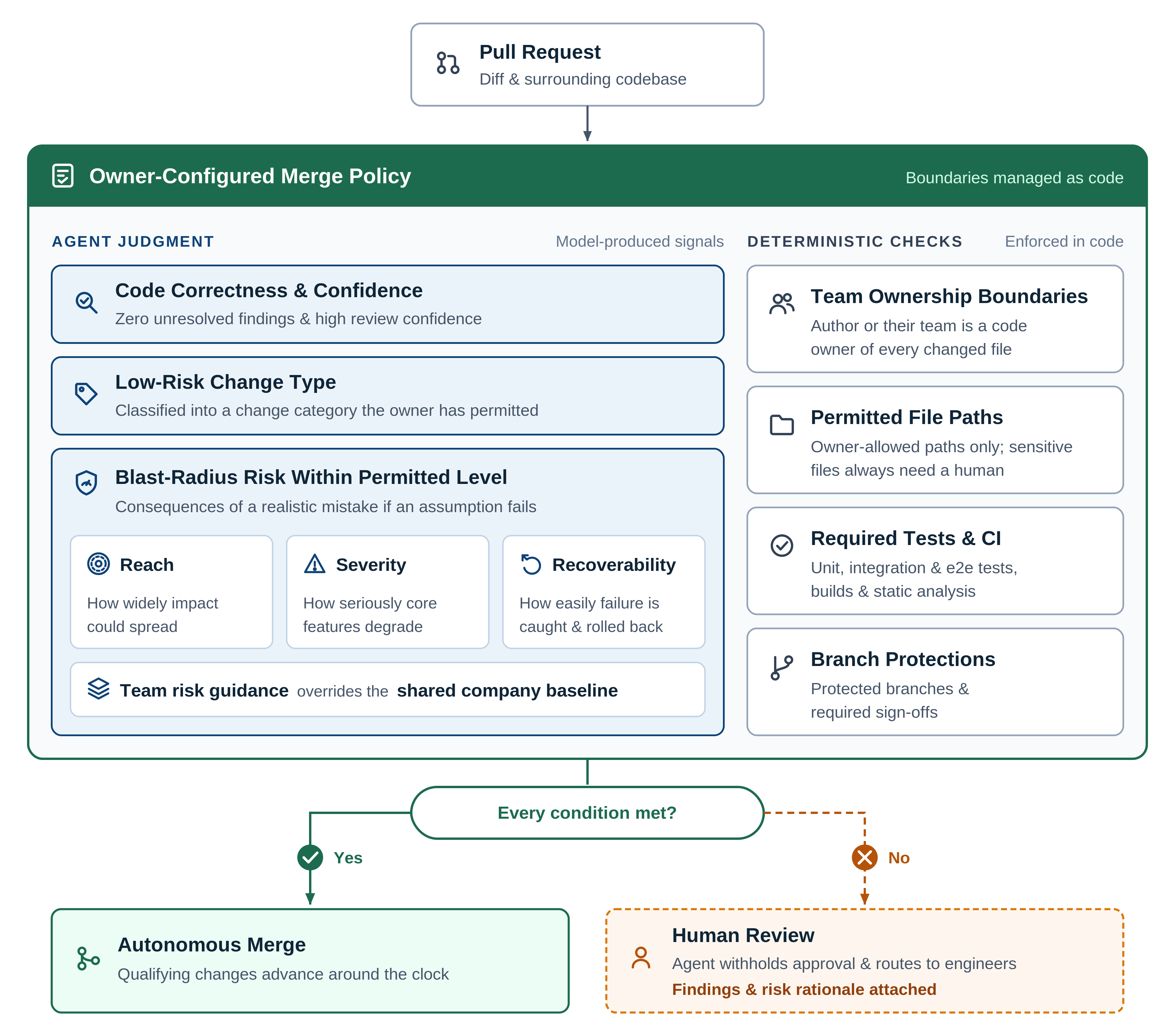}
  \caption{Team risk guidance layers onto a shared baseline to evaluate reach, severity, and recoverability alongside correctness and deterministic policy boundaries.}
  \Description{A pull request enters an owner-configured merge policy managed as code that combines agent judgment on code correctness and confidence, low-risk change type, and blast-radius risk across reach, severity, and recoverability with deterministic checks on team ownership boundaries, permitted file paths, required tests and CI, and branch protections. Only when every condition is met does the change merge autonomously; otherwise approval is withheld and routed to human review with findings and risk rationale attached.}
  \label{fig:layered-risk}
\end{figure}

\section{Autonomy Built on Engineering Judgment}\label{sec:autonomy}

Fast, high-signal review removes friction while an author iterates, but if every pull request still waits in a queue for human sign-off, review remains a calendar bottleneck. Once our production data and evaluation suites established strong confidence in the agent's alignment with human judgment, the natural next evolution was letting it approve and merge pull requests on its own, starting with a narrow slice of changes with a low risk profile. Since its first autonomous merge in July 2026, our code review agent has autonomously landed more than 15,000 pull requests across a steadily growing set of opted-in repositories, allowing qualifying changes to move forward around the clock as more teams onboard and expand scope where the evidence supports it.

\subsection{Layered Risk Assessment and Engineer-Defined Boundaries}

Code correctness and change risk are distinct questions: a pull request can be cleanly implemented with zero defects in the diff and still warrant human oversight because of what could happen if an assumption fails in production. A small retry-backoff tweak inside an isolated service with fast rollback carries very different stakes from the exact same code inside a shared library that every service depends on. To capture that difference, autonomous merge evaluates blast radius alongside correctness across three dimensions: \textbf{reach}, measuring how widely impact could spread; \textbf{severity}, measuring how seriously functionality would degrade; and \textbf{recoverability}, measuring how easily a failure can be detected and rolled back. A shared company baseline sets default expectations across those dimensions, and because blast radius depends on domain context, teams can layer system-specific risk guidance on top of that baseline for any approval policy to define what raises or lowers risk in that scope.

Repository owners compose these approval policies as code alongside existing code ownership rules, branch protections, and required CI checks, including automated unit and integration tests. Because each repository can define multiple policies that pair tailored risk thresholds and guidance with deterministic constraints on file paths, authorship, and change scope, teams can express rich, fine-grained guardrails for different parts of the same codebase without loosening safety elsewhere. For any policy to approve a change, the pull request must satisfy its scope, pass all required tests and checks, complete review with zero unresolved findings, clear strict confidence thresholds, and stay within any configured risk threshold (Figure~\ref{fig:layered-risk}). Whenever a change falls outside those boundaries or the agent lacks sufficient confidence, it withholds approval and routes the pull request to human review with its findings and risk rationale attached. Changes in high-consequence domains require review proportionate to their risk before autonomy is enabled, and services must meet the reliability maturity bar defined for their risk level before their owners can opt-in.

\begin{figure*}[t]
  \centering
  \includegraphics[width=0.94\textwidth, trim=34bp 58bp 30bp 44bp, clip]{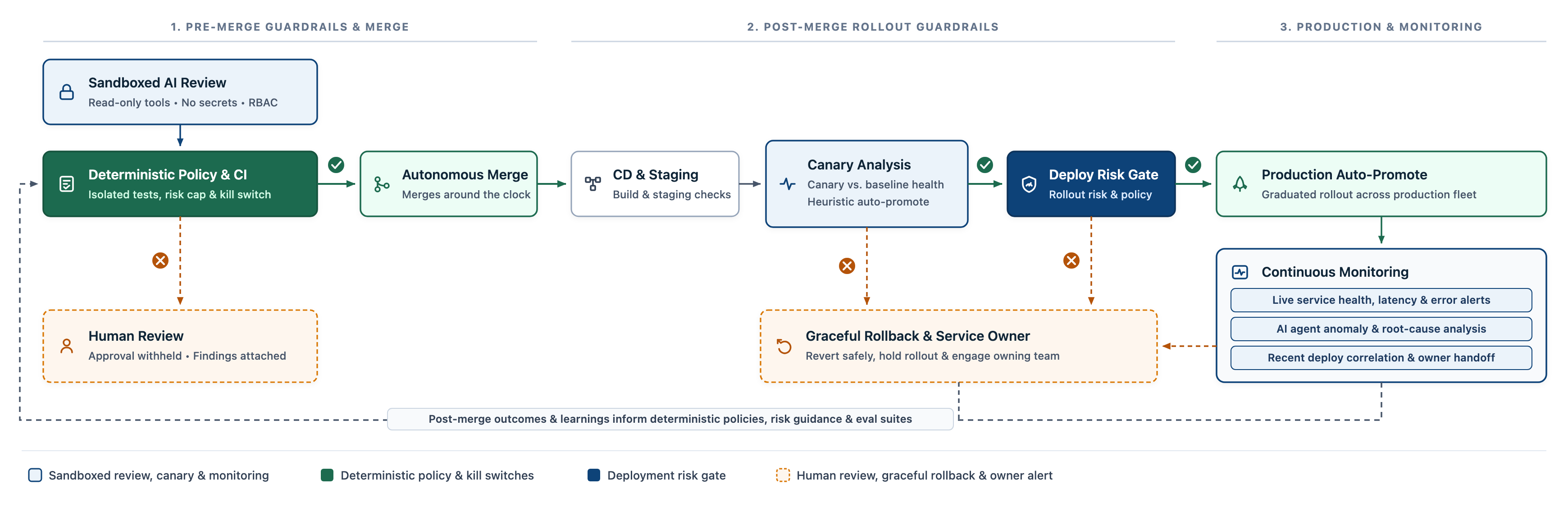}
  \caption{Sandboxed review, post-merge canary and deployment risk gates, and AI-assisted production monitoring trigger graceful rollback and service owner involvement on anomalies while feeding learnings back into pre-merge policies.}
  \Description{Across pre-merge runtime isolation and policy gates, post-merge canary analysis and deployment risk gates, and continuous production monitoring with AI agent anomaly and root-cause analysis, safeguards trigger graceful rollback and service owner involvement on anomalies while feeding post-merge learnings back into deterministic policies, risk guidance, and evaluation suites.}
  \label{fig:autonomy-guardrails}
\end{figure*}

\subsection{Runtime Security and\texorpdfstring{\\}{ }Deterministic Guardrails}

Giving an autonomous agent authority in the delivery pipeline requires treating the agent itself as security-critical infrastructure, reflecting how we build security into the foundation of our platform~\cite{grinstead2026securing}. Every pull request diff, commit message, and comment is treated as untrusted input, with boundaries enforced in the runtime rather than through prompt instructions:

\begin{itemize}
  \item \textbf{Sandboxed workspaces and execution isolation:} Each review operates against a fresh, ephemeral checkout cleaned up upon completion, restricted to a strict allowlist of read-only inspection tools bound to that workspace. By design, we separate semantic review from dynamic execution: untrusted build targets and unit or end-to-end integration suites run in dedicated, hardened CI environments whose results feed directly into the merge gate, keeping arbitrary code execution strictly isolated from the review runtime.
  \item \textbf{No secrets in the review environment:} Each review runs in a fresh scope with no secrets or credentials ever exposed in the~environment.
  \item \textbf{Role-based access control:} Repository and context access is strictly bound to the permissions authorized for that review, preventing privilege escalation.
  \item \textbf{Deterministic gates outside the model loop:} Our models produce findings, confidence scores, and risk assessments, while deterministic code enforces policy eligibility, branch protections, and instant kill switches that let teams narrow scope or disable autonomy immediately.
\end{itemize}

Safeguards extend past merge as changes deploy to production (Figure~\ref{fig:autonomy-guardrails}). After build and staging checks, automated canary analysis compares live service health against baseline telemetry, deployment risk gates govern promotion, and automated rollback or hold safeguards halt rollout whenever anomalies surface. Once in production, continuous monitoring pairs live health alerting with AI reliability agents that watch metrics, logs, and recent deployments around the clock to detect subtle anomalies and investigate root causes, enabling graceful rollback and engaging service owners whenever human intervention is needed. Those post-merge outcomes also feed back into our deterministic policies, risk guidance, and evaluation suites so our guardrails keep sharpening over time.

\section{Keeping Thorough Review\texorpdfstring{\\}{ }Sustainable at Scale}\label{sec:efficiency}

Sustaining deep, codebase-aware review across thousands of reviews every day requires minimizing overhead across three layers: the agent runtime, repository checkout, and model context~reuse.

\subsection{A Purpose-Built Agent Harness}

Open-source and vendor agent harnesses are great choices for interactive coding tasks where an engineer steers a single session. High-volume code review has a very different workload shape: hundreds of reviews running concurrently in the background, each fanning out into multiple parallel sub-agents under a strictly sandboxed runtime. Because available vendor harness SDKs often spawn a separate subprocess per agent session, that fan-out quickly exhausts host memory. Building a lightweight harness tailored to our standard on-premises backend infrastructure cut per-review memory footprint and runtime hosting cost by roughly 97\%: when benchmarked against concurrent production workloads, it supported 38$\times$ as many concurrent reviews per host as off-the-shelf SDKs, with equivalent review quality and 30\% lower median latency.

We designed the harness around clean provider abstractions integrated with our internal LLM gateway, so swapping the underlying model, shifting traffic across providers, or plugging in an open-source or vendor framework when it fits our needs requires no changes to our review pipelines, tooling, or guardrails. Owning the top-level harness also gives us end-to-end auditability, granular cost attribution for budgeting, and structured telemetry for full visibility into every model call, tool invocation, and execution step.

\subsection{An Optimized Clone Orchestrator}

Giving every review full repository context means thousands of clone operations every day. Handled naively, that alone would generate more git traffic than the rest of Roblox engineering combined. Instead, we built a clone orchestrator that provisions an isolated, shallow checkout of the exact commit under review and blocks large binary assets at the configuration level, so the agent sees the complete source tree without the cost of a full clone. To preserve historical context without transferring gigabytes of past file contents, the orchestrator pairs that checkout with a blobless history fetch that makes the repository's commit history and directory trees available in seconds while streaming individual historical file blobs dynamically on demand only when the agent inspects a past commit or blame line. For our largest repositories, hosts also keep a prewarmed reference clone so new reviews fetch only missing git objects over the network, cutting clone times by up to 10$\times$ and delivering both full codebase context and rich history within seconds under minimal source-control load.

\begin{figure}[t]
  \centering
  \includegraphics[width=0.88\columnwidth, trim=52bp 48bp 50bp 130bp, clip]{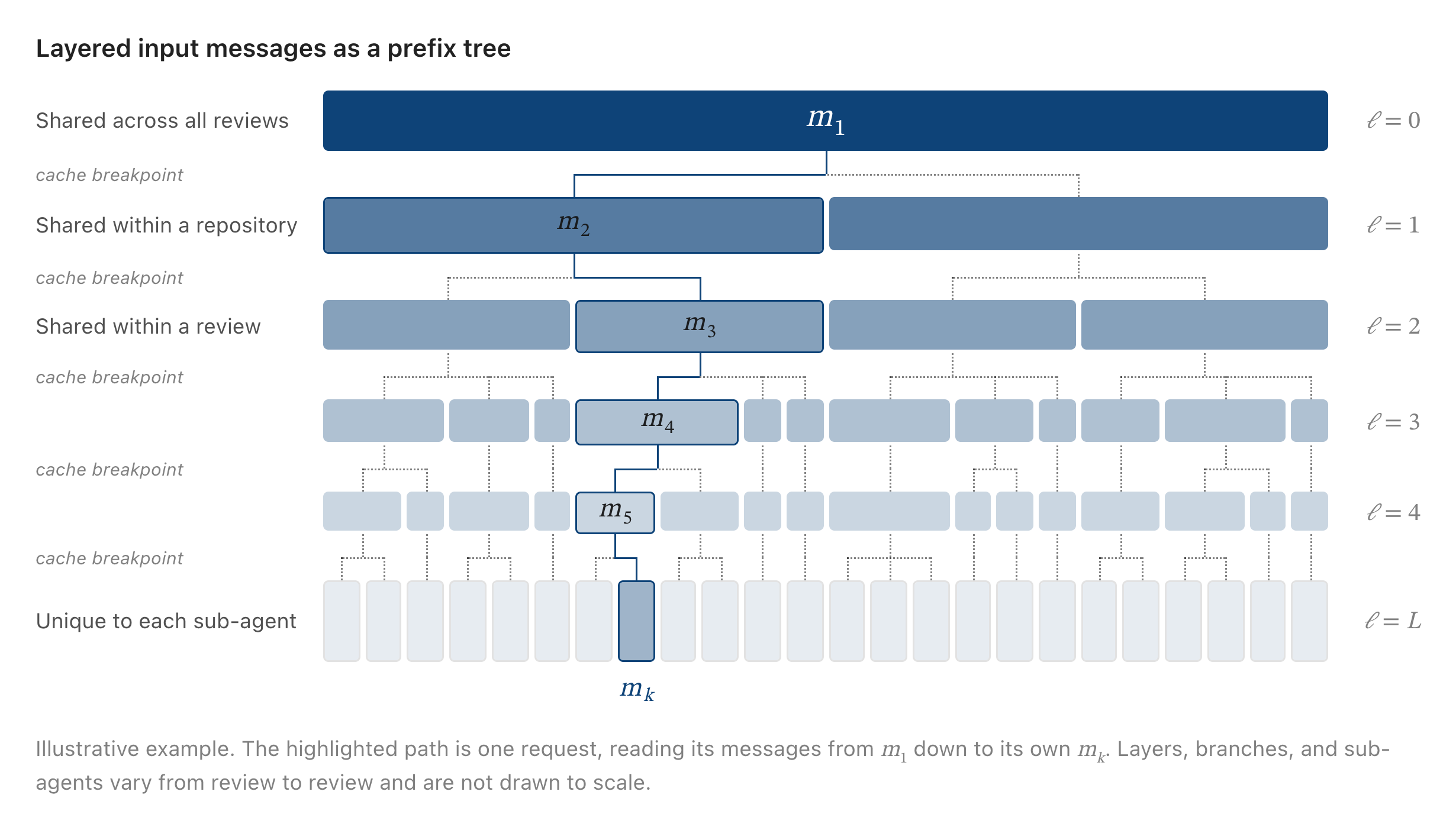}
  \caption{Each request follows a path through shared context to its own specific input. Cache breakpoints preserve reuse as the requests diverge.}
  \Description{A prefix tree layers input messages shared across all reviews, within a repository, and within a review before branching into request-specific context. One highlighted path traces a request through the shared cache prefixes.}
  \label{fig:layering-tree}
\end{figure}

\subsection{Reusing Context Across\texorpdfstring{\\}{ }Parallel Model Calls}

Code review is heavily input-bound: large diffs, repository context, and exemplars flow in, while concise findings flow out. When a review fans out across multiple sub-agents, maximizing prompt cache reuse across those parallel requests is our biggest lever on inference cost. Doing so requires controlling both \textbf{message structure} and \textbf{request timing}:

\begin{itemize}
  \item \textbf{Prefix layering:} Providers match prompt caches only on exact prefixes at message boundaries. Our harness layers messages from most globally reusable, such as system instructions and tools, to repository context, down to the pull request diff before adding task-specific input (Figure~\ref{fig:layering-tree}).
  \item \textbf{Uniform shared context over token trimming:} Early versions of the Alignment Engine sent each exemplar agent a filtered diff slice covering only its target files; since every slice differed, each sub-agent missed the cache and paid to write its own copy. Sending the complete, byte-identical diff as a shared prefix and enforcing file scoping deterministically in the harness raised the share of exemplar input served from cache in production from 76\% to 90\%, cutting cost per input token by roughly 40\% while holding review quality steady.
  \item \textbf{Coordinated cache warmup:} A cache entry becomes readable only after the first request finishes writing the prefix. If parallel sub-agents dispatch simultaneously, they race the write, miss the cache, and pay redundant write premiums. Our harness sends a lightweight warmup request to write the shared prefix once and waits for the cache entry to land before fanning out parallel requests.
\end{itemize}

For \(N\) parallel requests sharing a prefix, let \(W\) be the cost of writing that prefix to cache and \(R\) the cost of reading it from cache. Without warmup, \(m\) concurrent requests, where \(1 \le m \le N\), miss the cache and each pay \(W\) while the remaining \(N - m\) requests read it; with coordinated warmup, a single request writes the prefix once before all \(N\) requests read from cache:

\begin{equation}
\begin{aligned}
C_{\text{without warmup}} &= mW + (N - m)R, \\
C_{\text{with warmup}} &= W + NR.
\end{aligned}
\end{equation}

Warmup pays for itself as soon as a second request would have missed the cache, \(m \ge 2\). In an illustrative five-request fan-out where \(N = 5\), \(W = 1.25\), and \(R = 0.10\) cost units, coordinating warmup cuts shared-prefix input cost by 56\% when three requests miss, dropping from 3.95 to 1.75 units, and by 72\% when all five miss, dropping from 6.25 to 1.75 units, with task-specific input and output costs accounted for separately.

Together, a purpose-built agent harness, an optimized clone orchestrator, and coordinated context reuse fundamentally change the unit economics of deep AI code review. Combined with context engineering across the stack, these choices cut average cost per review by more than 86\% and improved median latency 3$\times$ without compromising review quality, keeping deep, high-signal review fast and sustainable across thousands of pull requests every day with ample headroom as volume grows.

\section{Looking Ahead}\label{sec:looking-ahead}

Our North Star is a delivery pipeline where safe, well-verified changes reach production around the clock without waiting in a review queue, and where human attention is reserved for the architectural and product decisions that truly need it. Trust is not granted once at merge; it is verified continuously across authorship, review, policy gates, and live production health. The line between what the agent can safely approve on its own and what requires a human engineer will continue to advance as frontier models improve, the agent's institutional knowledge and evaluations deepen, and post-merge production signals feed back into pre-merge risk assessment.

Generating code will only get faster and cheaper from here; the enduring engineering challenge is knowing what we can safely trust in production. Operating at Roblox scale leaves no room to trade rigor for speed. By encoding our collective engineering judgment into the standards, evaluations, and safeguards that govern every pull request, we are building a review system whose rigor compounds with every change, scaling our confidence in what reaches production right alongside our ability to build.

\end{document}